# Information-centric photonics for spectroscopic intelligence

Chunhui Yao[1,2†], Hao Deng[1,2†], Jie Ma[2†], Kunyu Wu[1,2], Kaihuai Yao[2], Yang Shi[1], Lingzhi Luo[1,2], Ting Yan[2], Liang Ming[2], Yuxiao Ye[2], Daping Chu[1], Ian White[1,3], Richard Penty[1], Tawfique Hasan[1], Qixiang Cheng[1,2*]

1. Electrical Engineering Division, Department of Engineering, University of Cambridge, UK
2. GlitterinTech Ltd (光引科技), Xuzhou, China
3. University of Bath, Bath, UK

[†]These authors contributed equally;
**qc223@cam.ac.uk.*

## Abstract

The rise of data-driven research and engineering calls for sensing technologies to continuously acquire real-world information at both speed and scale[1–6]. Spectroscopic sensors have undergone steady miniaturization[7–9]; however, their development remains dominated by conventional static metrics[10–12], whereas numerous applications demand dynamic spectral-data productivity to uncover insights beyond individual measurements[13–19]. Here, we redefine the design philosophy of spectroscopic sensing from an information-centric perspective and, accordingly, propose an all-optical physics-native Fourier engine (APFE). It exploits on-chip programmable Fourier-harmonic processing to map spectral content directly onto a single-detector output as light propagates through the system, functioning as either a direct-readout spectrometer or a Fourier-coefficient extractor. With this computation-free advantage, APFE translates broadband (500 nm coverage), low-noise (~56 dB signal-to-noise ratio), high-speed (up to 320 kHz) sampling into an ultrahigh spectral-data throughput of 2.59 Mbit $s^{-1}$, and robustly produces over one billion spectra throughout a ten-month testing period. Furthermore, we demonstrate APFE as a low-cost (sub-$10), general-purpose information infrastructure that expands the functional landscape of miniaturized spectroscopy, delivering record-level performance across disparate domains. Examples include wearable/embeddable monitoring of biophysical processes and robotic mechanics (4.82 mN contact-force accuracy; 100% success in tactile material classification), optoacoustic sensing for real-time voiceprint analysis (<0.01 Hz frequency resolution; 99.91% accuracy on AudioMNIST), and metrology-grade three-dimensional topographic imaging (9.20 nm axial resolution) with automated pattern recognition and adaptive feedback. Our work unlocks new frontiers in spectroscopic intelligence, seamlessly unifying sensing, inference and action within a closed loop.

## Main

In the age of AI, scientific and engineering advances increasingly rely on the scale, quality and continuity of data supply[1–3], placing greater demands on frontend sensors to translate the physical world into machine-readable information[4–6]. Optical spectroscopy is among the most information-rich sensing modalities, with recent years witnessing substantial progress in its miniaturization[7–9]. Yet, current spectrometer research remains largely centered on static metrics, such as bandwidth, resolution and footprint[10–12]. By contrast, numerous spectroscopic applications—from chemical monitoring[13,14] and environmental surveillance[15] to digital healthcare[16], robotic perception[17,18] and smart manufacturing[19]—necessitate dynamic, data-intensive sensing, where critical insights often lie beyond individual spectral measurements, stemming instead from their temporal evolution and large-scale data patterns.

Consequently, extending miniaturized spectroscopy beyond sparse, discrete sampling towards persistent spectral streaming has become imperative (Fig. 1a). This shift, in turn, calls for a fundamental rethinking of its design philosophy and evaluation criteria. Inspired by Shannon's information theory[20,21] and the volume–velocity principles of data science[22,23], we formulate a general mathematical framework that quantifies spectroscopic sensors’ informatic performance based on their intrinsic physical attributes (Extended Data Fig. 1; Methods; Supplementary Sections 1–3). It encompasses two complementary dimensions: effective spectral-data throughput and cumulative data scale. The former quantifies the accessible information generated per unit time, jointly governed by factors such as hardware speed, spectral-encoding efficiency, noise performance, and computational latency[24]. The latter reflects the accumulation of sequential observations into coherent datasets, which requires long-term stability and consistency[25]. Together, these two dimensions define the landscape of achievable functionalities, where increasing throughput and data scale allow richer dynamic analysis and more sophisticated learning, progressing from routine spectral probing to real-time inference and closed-loop autonomy (Fig. 1b).

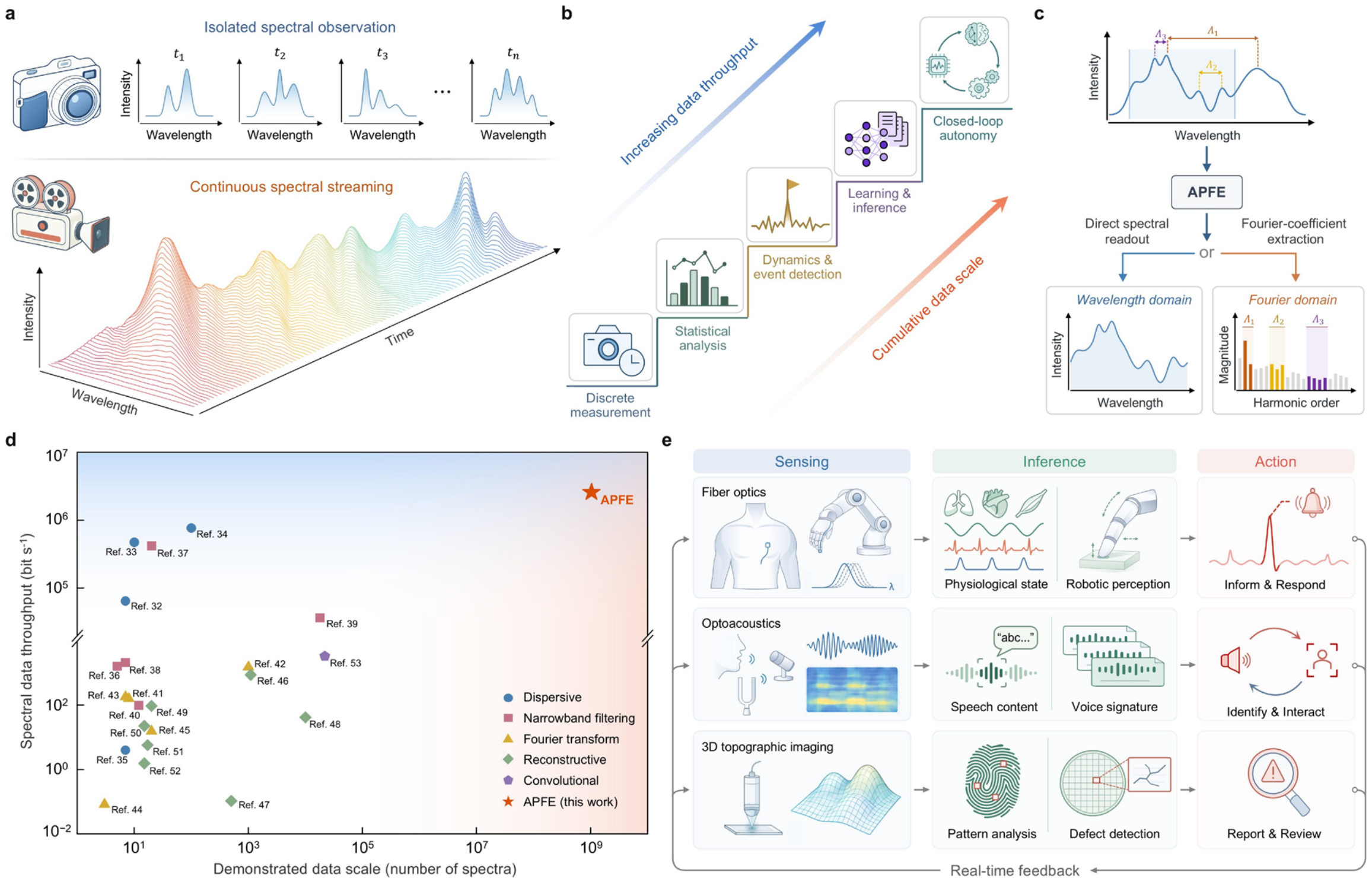

**Fig. 1 | APFE: an ultrahigh-throughput, massive-scale spectroscopic engine for intelligent and autonomous sensing.** **a**, Conceptual illustration of the transition from static measurements to persistent streaming to empower emerging data-intensive spectroscopic tasks. **b**, Expansion of spectroscopic sensors’ functional landscape with increasing data throughput and cumulative data scale, evolving from basic spectral characterization to dynamic tracking and event detection, and ultimately to real-time perception and closed-loop autonomy. **c**, Conceptual illustration of APFE's dual computation-free functionalities for processing arbitrary input spectra, allowing either direct readout of selected spectral segments in the wavelength domain or extraction of Fourier-series coefficients in the Fourier domain to reveal characteristic spectral periodicities. **d**, Comparison of APFE with state-of-the-art miniaturized spectrometers in terms of spectral-data throughput and experimentally demonstrated data scale, highlighting its pronounced advantages along both dimensions. See Methods and Supplementary Sections 1–3 for details. **e**, Representative demonstrations of APFE as a universal spectral information infrastructure for diverse sensing configurations and applications, closing the loop from spectral measurement, intelligent inference to autonomous action in real time.

Nonetheless, meeting such throughput–scale demands, especially within a compact form factor, poses a formidable challenge. For example, spatial-division spectrometers with dispersive elements or filter arrays may support high absolute throughput by scaling parallel channels, but at the cost of proportionally increased size, detector count and circuitry overhead[26]. Likewise, temporal-division approaches with tunable filters or interferometers face inevitable trade-offs among measurement speed, structural intricacy, and spectral performance. Reconstructive spectroscopy, in contrast, relaxes hardware constraints by offloading complexity to backend algorithms[27]. Yet, the resulting computational burden can readily become the throughput bottleneck, causing data backlogs and desynchronization[28]. Meanwhile, its reliance on prior knowledge, e.g., predefined regularization hyperparameters and sparsity assumptions, hinders faithful tracking of time-varying inputs[29,30].

Alongside throughput, amassing large volumes of reliable spectral data requires overcoming practical obstacles, such as environmental drift, calibration variations, and material aging[31]. These long-timescale concerns, however, are still insufficiently investigated or addressed in reported studies.

Here, we present an all-optical physics-native Fourier engine (APFE) that establishes a new paradigm of ultrahigh-throughput, massive-scale spectral informatics. APFE employs a unique photonic architecture to physically instantiate a programmable Fourier-harmonic operator, harnessing light propagation itself to directly map spectral information onto the time-domain output of a single photodetector (PD), thus eliminating the need for digital computation. Through different programming schemes, APFE offers two distinct functions (Fig. 1c): (1) a direct-readout spectrometer that renders arbitrary segments of an input spectrum into temporal intensity traces; (2) a Fourier-coefficient extractor that flexibly retrieves target Fourier-series coefficients to reveal spectral periodicities and characteristic oscillatory features. Experimentally, APFE is fabricated on a standard silicon-on-insulator (SOI) platform and undergoes full optoelectronic packaging. It combines a millimeter-scale footprint, sub-$10 photonic production cost, ultra-wide near-infrared (NIR) bandwidth of 500 nm, and sampling rates reaching 320 kHz, delivering a spectral-data throughput exceeding 2.59 Mbit $s^{-1}$. Over a ten-month experimental campaign, APFE maintains a robust signal-to-noise ratio (SNR) of 56 dB, and accumulates over a billion experimental spectra. These metrics highlight APFE’s unprecedented spectral-data productivity over other miniaturized devices[32–53] (Fig. 1d; Supplementary Tables S1, S2).

We further demonstrate APFE as a universal, AI-fueling information infrastructure that vastly extends the practical reach of miniaturized spectroscopy, delivering record-breaking performance across diverse application domains (Fig. 1e; see summary in Extended Data Table 1). First, APFE showcases wearable/embeddable monitoring of human and robotic systems, resolving both gradual variations and rapid transients with task-oriented perception, from respiratory, muscular, and cardiac activity to posture tracking, tactile sensing (4.82 mN force accuracy), and contact-material recognition (100% classification rate). We also repurpose APFE as a hyper-resolving optoacoustic sensor (<0.01 Hz frequency resolution), streaming dense wavelength-time data matrices into deep-learning-based algorithmic workflows for real-time interpretation. For instance, it distinguishes various metallic materials from their impact acoustic signatures and, on the AudioMNIST benchmark[54] (30,000 spoken-digit samples from 60 speakers), simultaneously recognizes spoken content and speaker identity with accuracies of 99.91% and 98.71%, respectively. Moreover, APFE is configured as a metrology-grade scanning imager for 3D topography, realizing micrometer-scale lateral and nanometer-scale axial resolutions (2.46 µm; 9.20 nm). Exemplified by fingerprint imaging and wafer inspection, the system fuses rapid surface profiling with computer-vision models to accomplish in situ pattern analysis (e.g., biometric identification and fabrication-defect detection), providing automated reporting and adaptive feedback. Collectively, these results illustrate a seamless sensing–inference–action continuum, heralding a new era of intelligent and autonomous spectroscopy.

# Results

## Principle, design, and characterization

Conventional benchmarking in miniaturized spectroscopy remains dominated by static metrics, lacking a unified criterion to evaluate how rapidly and consistently spectral information can be generated for downstream tasks. To bridge this gap, we propose an information-centric mathematical framework for quantitative assessment across different classes of spectroscopic sensors, derived explicitly from their intrinsic physical properties. Details are provided in Methods and Supplementary Sections 1–3. Intuitively, we first define a sensor’s spectral-data throughput $\Phi$ as the product of its output rate of complete spectra $r_{\text{out}}$ and the effective data payload carried by each spectrum $\mathcal{L}_{\text{spec}}$:

$$\Phi = r_{\text{out}} \mathcal{L}_{\text{spec}} \tag{1}$$

Here, $r_{\text{out}}$ represents an end-to-end measure determined by the full sensing chain from frontend optical sampling to any required backend computation, while $\mathcal{L}_{\text{spec}}$ can be further written as:

$$\mathcal{L}_{\text{spec}} = \sum_{i=1}^{N_{\text{eff}}} b_{\text{noise},i} \tag{2}$$

where $N_{\text{eff}}$ denotes the effective number of independent spectral modes (i.e., spectral degrees of freedom), and $b_{\text{noise},i}$ is the noise-resolved bit depth associated with the $i$th mode (i.e., the maximum distinguishable digital precision permitted by its noise floor). Over sustained operation, the achievable spectral data scale is therefore governed by the actual acquisition duration and the sensor’s long-term ability to maintain its throughput and SNR within acceptable limits.

Guided by this framework, we prioritize both information-acquisition efficiency and operational robustness in APFE’s design, leveraging mature photonic platforms and established building blocks. Architecturally, APFE comprises only a bank of unbalanced Mach–Zehnder interferometers (MZIs) with proportionally increasing path-length differences, $\Delta L_n = n\Delta L\ (n = 1,2, \ldots, K)$, collectively forming a physical Fourier-harmonic basis (Fig. 2a). At the output, a dedicated combining network directs all MZI channels to a single PD to execute incoherent power summation. For an input spectrum $S(\lambda)$, its projection onto the $n$th harmonic (i.e., the $n$th MZI) can be decomposed into cosine and sine quadratures, denoted $C_n$ and $D_n$, respectively (Methods). Programming the phase shift $\phi_n(t)$ of each MZI then controls the recombination of these quadratures (i.e., the relative weighting of $C_n$ and $D_n$). Summing across all channels yields:

$$P(t) = P_{\text{DC}} + a \sum_{n=1}^{K} [C_n \cos\phi_n(t) - D_n \sin\phi_n(t)] \tag{3}$$

where $P_{\text{DC}}$ represents the summed DC power, and $a$ is a weight coefficient.

Consequently, different programming strategies enable the same hardware to perform distinct operations (Fig. 2b). First, by applying proportional phase shifts to successive MZIs in accordance with their harmonic orders, APFE physically realizes Fourier synthesis in the optical domain (Methods). As these coordinated phase shifts evolve in time, the input spectrum is mapped onto the PD temporal waveform for in-sensor direct readout. The spectral span of each readout is set by the maximum free spectral range (FSR) of the first-order MZI, written as $\text{FSR}_{\text{max}} = \lambda^2/n_g\Delta L$, where $n_g$ is the group index. The inherent periodicity of the Fourier harmonics further allows the same readout to occur within any of its FSR cycles, granting a theoretically unbounded working bandwidth (Supplementary Section 4). The resolution is instead dictated by the highest harmonic order $K$ (Supplementary Section 4), following $\delta\lambda_{\text{res}} \cong \text{FSR}_{\text{max}}/2(K + 1)$, i.e., scaling reciprocally with the number of MZIs.

Alternatively, APFE enables direct access to the Fourier representation of input spectra. By interrogating a selected harmonic under complementary quadrature phase states, its cosine and sine components can be retrieved to obtain the corresponding complex Fourier coefficient (Methods). This provides rapid, flexible access to key Fourier features without requiring full-spectrum recovery, making it particularly advantageous for inputs with pronounced periodic structures, such as interferometric spectra. Notably, these two functions possess mathematical equivalence (Supplementary Section 5).

Figure 2c presents a fully packaged APFE, which comprises a 32-stage, thermo-optic (TO) MZI array with dispersion-engineered ultra-broadband splitters (Supplementary Fig. S4), and an edge-mounted surface PD for incoherent output summation (Methods). The overall photonic production cost is estimated at $5–7, which rises to $80–90 with all the control and readout electronics included (Supplementary Table S4). The spectral oscillation periods of successive MZIs are systematically tailored into a well-ordered harmonic progression to establish the desired Fourier basis (Fig. 2d; Supplementary Section 8). The temporal response is characterized by measuring laser inputs at different wavelengths under increasing modulation frequencies, revealing a 3-dB bandwidth of ~320 kHz (Fig. 2e; Supplementary Section 9). Throughout a prolonged ten-month testing period, APFE maintains a robust SNR within 54–58 dB amid recurrent system restarts (Fig. 2f), with each value calculated from 10,000 repeated laser measurements (Supplementary Eqs. S5–S6; Fig. S7). Together, these key attributes—efficient spectral encoding, rapid sampling, and low-noise behavior—endow APFE with an ultrahigh throughput of 2.59 Mbit $s^{-1}$ (Eqs. 1–2; Supplementary Fig. S2). Meanwhile, APFE has amassed an extensive collection of over one billion experimental spectra—a data scale prohibitively time-consuming to achieve with most conventional spectrometer systems (Supplementary Table S5).

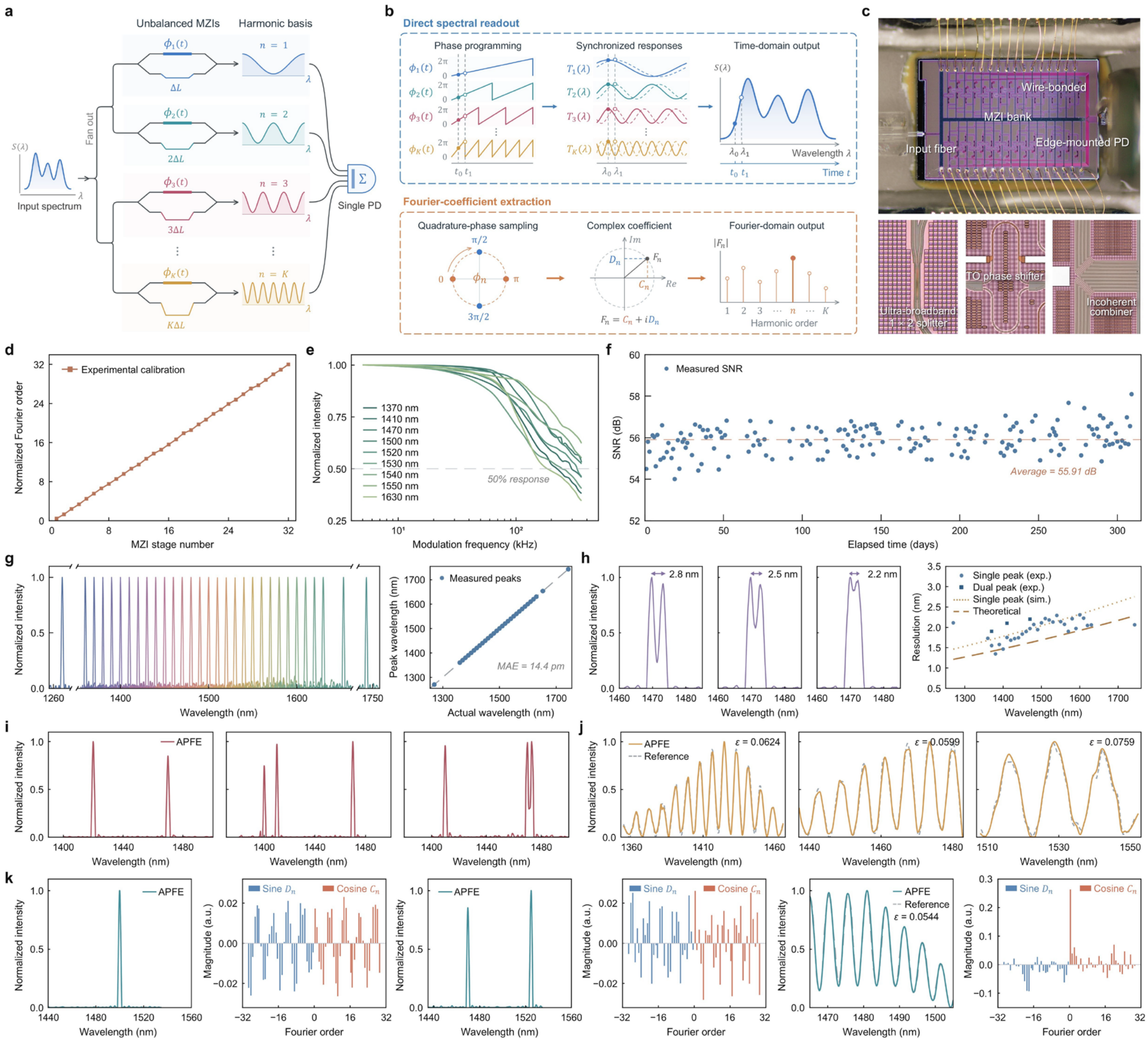

**Fig. 2 | APFE architecture and performance characterization.** **a**, Architectural schematic featuring a programmable MZI array with harmonic path-length differences and incoherent output summation onto a single photodetector. **b**, Two distinct operational schemes of APFE: direct spectral readout through coordinated phase modulation (top) and Fourier-coefficient extraction through selective quadrature interrogation (bottom). **c**, Photograph of the fully packaged APFE and micrographs of key photonic components. **d**, Experimental calibration of the MZI spectral oscillation orders, illustrating the designed harmonic progression. **e**, Temporal responses measured at different modulation frequencies under various inputs. **f**, Long-term stability testing spanning over ten months, maintaining a robust SNR of 54–58 dB despite repeated system restarts. **g**, Bandwidth characterization: measured laser peaks across an ultra-wide spectral range of around 500 nm (left), and comparison of measured versus actual peak positions, yielding a mean absolute error (MAE) of 14.4 pm (right). **h**, Resolution characterization: representative dual-peak measurements with varying spacings (left), and spectral resolution across the full operating bandwidth validated via single- and dual-peak measurements, compared with simulations and theoretical predictions (right). **i**, Direct spectral readout of discrete multi-peak signals with varying peak configurations. **j**, Direct spectral readout of broadband continuous spectra with complex interference fringes. **k**, Fourier-coefficient extraction from single-peak (left), dual-peak (middle) and continuous interference spectra (right), showing the measured cosine and sine quadratures across harmonic orders and the corresponding spectra recovered from these coefficients, with pronounced harmonic peaks reflecting characteristic spectral periodicities.

APFE’s spectral performance is rigorously examined across diverse input profiles (see Supplementary Section 11 for extended results and discussion). Figure 2g depicts the measured laser lines spanning an ~500 nm NIR range, with peak-wavelength precision at the 10-pm level. A series of single- and dual-peak testing confirms a spectral resolution of approximately 1.2–2.5 nm across the operating window, aligning closely with simulations and theoretical predictions (Fig. 2h). This resolution further improves proportionally with increasing MZI stages, reaching, e.g., 1.05, 0.53 and 0.26 nm at 1550 nm for 64-, 128- and 256-stage configurations, respectively (Supplementary Fig. S3). Spectral accuracy is also verified using arbitrary multi-peak discrete signals (Fig. 2i) and complex broadband continuous spectra (Fig. 2j), realizing L2-norm relative errors around 0.05. Moreover, we validate Fourier-coefficient extraction across various input spectra (Fig. 2k; Supplementary Fig. S8), measuring the cosine and sine quadratures at different harmonic orders and reproducing the spectral profiles through Fourier-series recovery. The extracted coefficients faithfully reveal characteristic spectral periodicities, as evidenced by pronounced harmonic peaks in those interference spectra.

## Fiber-optic sensing

Fiber-optic sensing stands as a cornerstone technology for capturing dynamic physical processes, valued for its broad applicability, high sensitivity, and deployment flexibility. Nevertheless, traditional configurations hinge upon cumbersome interrogation systems centered around tunable lasers or spectrum analyzers[55]. APFE breaks this long-standing constraint by providing a compact spectral readout interface. We demonstrate this applicability across two demanding domains: human healthcare and robotic perception (Fig. 3a).

First, APFE is coupled with fiber Bragg grating (FBG) sensors adapted for wearable placement on the chest, arm and neck (Methods; Supplementary Fig. S9), transducing the mechanically induced spectral shifts into time-resolved biological information. We start with respiratory monitoring (Fig. 3b), where APFE faithfully measures regular breathing rhythms, exercise-induced acceleration and transient interruptions during voluntary breath-holding, achieving 97.75% agreement in breathing rate with commercial reference (Eq. S29). APFE also enables intelligent fitness coaching, translating real-time muscular movements into actionable training insights. Exemplified by dumbbell curls, it resolves muscle contraction patterns throughout individual repetitions and quantifies deviations from the ideal range of motion, offering a practical route for exercise-form evaluation and corrective feedback (Fig. 3c). In addition, APFE realizes high-fidelity, beat-to-beat acquisition of cardiac pulse waves, which holds profound value for cardiovascular tracking and personalized heart-health assessment. Capturing such subtle mechanical deformations requires both high sensing sensitivity and temporal resolution. Figure 3d showcases a sustained monitoring session spanning a participant’s rest, exercise and subsequent recovery, revealing a heart rate rise above 130 beats $min^{-1}$ followed by a gradual decline to below 90 beats $min^{-1}$. Additional participant testing results are presented in Supplementary Section 13.

We next incorporate APFE into a dexterous robotic hand for high-precision proprioceptive and tactile sensing (Methods). Specifically, FBGs distributed across the fingers continuously encode local compression and tension into spectral shifts, enabling real-time tracking of finger kinematics, joint state, and tactile interactions. Figure 3e presents the fingertip force readout under varying contact loads, achieving a millinewton-level force accuracy, with a root-mean-square error (RMSE) of 4.82 mN. This establishes a new benchmark in miniaturized optical force sensing, even outperforming many high-precision benchtop systems (Supplementary Table S6). Meanwhile, we demonstrate the continuous proprioceptive monitoring of finger motion over complete flexion–extension cycles (Supplementary Video 1). APFE accurately tracks the full kinematic evolution, including joint angle, angular velocity, and acceleration, with RMSEs of 0.045 rad, 0.169 rad $s^{-1}$ and 0.524 rad $s^{-2}$, respectively (Fig. 3f; Supplementary Fig. S11).

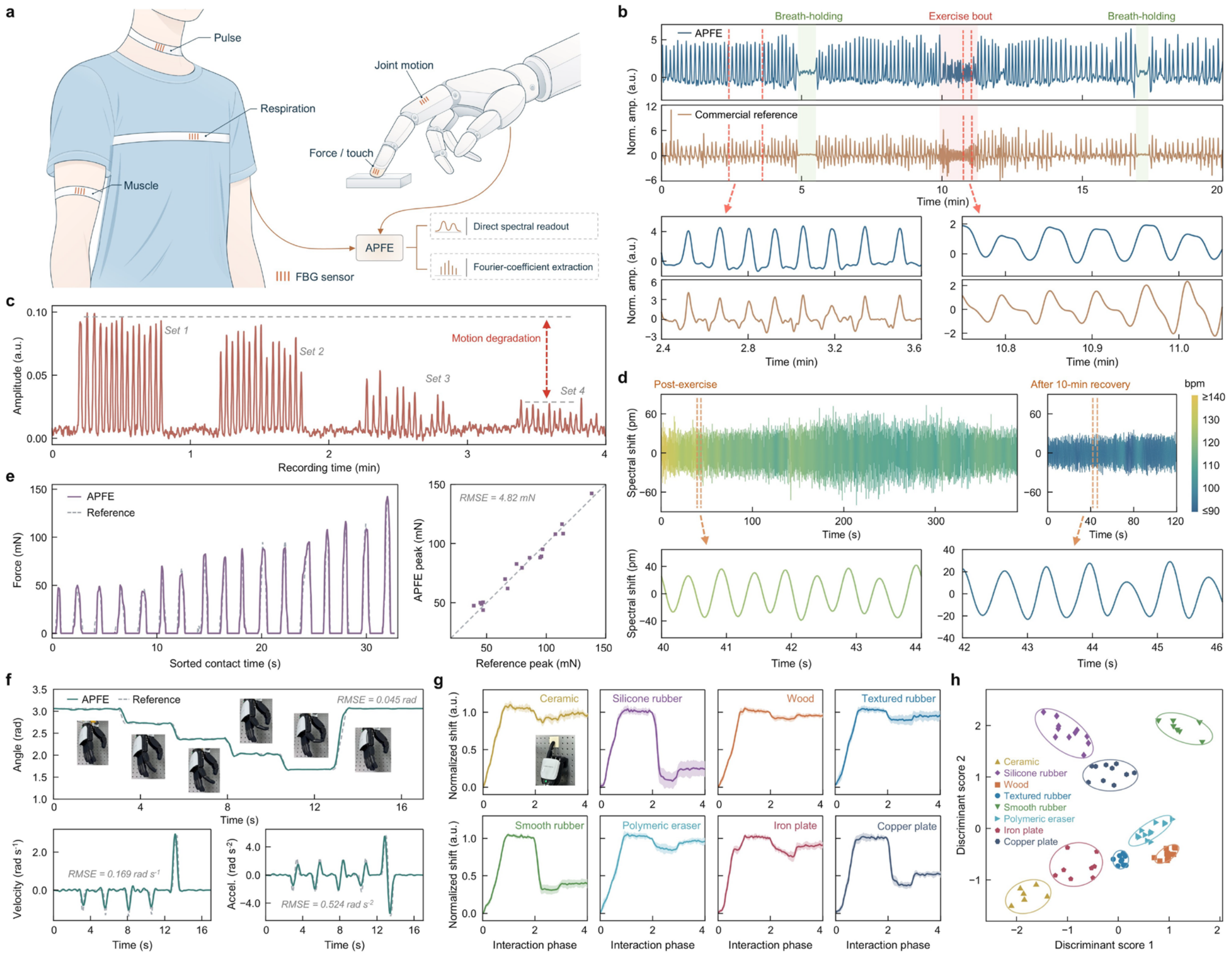

**Fig. 3 | Fiber-optic sensing for human physiology and robotic dynamics.** **a**, Schematic overview of APFE-enabled fiber-optic sensing for physiological monitoring and dexterous robotic perception. FBG sensors distributed across different locations capture diverse physical signals, with the resulting spectral responses acquired through either direct spectral readout or Fourier-coefficient extraction. **b**, Continuous respiratory monitoring, benchmarked against a commercial respiratory belt under varying breathing conditions, with magnified views highlighting representative waveforms across selected time intervals. **c**, Time-resolved muscle activity during successive sets of dumbbell curls, resolving individual contraction cycles and revealing progressive signal attenuation associated with motion degradation. **d**, Continuous cardiac pulse monitoring during a post-exercise recovery period, with color indicating instantaneous heart beats per minute (bpm) and magnified views showing representative pulse waveforms. **e**, Tactile force sensing under progressively varying and irregular contact loads applied to the fingertip (left), demonstrating millinewton-level force accuracy with a root-mean-square error (RMSE) of only 4.82 mN (right). **f**, Real-time proprioceptive tracking of robotic finger motion during flexion and extension, showing the retrieved joint angle, angular velocity and angular acceleration against references. Insets show the photographs of the corresponding robotic hand postures. **g**, Active tactile exploration for material recognition, revealing characteristic force-response trajectories through successive stages of pressing, sliding and recovery across materials spanning different categories. Inset shows the photograph of the robotic finger contacting a material sample. **h**, Two-dimensional feature-space visualization of the recorded tactile signatures, illustrating distinct clusters corresponding to the tested materials.

These nuanced force- and motion-resolving capabilities further empower the dexterous hand to perform active tactile perception. Analogous to human exploratory touch behavior, the robotic fingers sequentially press against an unknown object, slide across its surface and relax, during which APFE continuously captures rich, material-dependent mechanical signatures (e.g., elastic recovery, hysteresis, and frictional stick–slip dynamics; Supplementary Section 15). Tested across a range of common materials, including different types of metals, ceramics and rubbers, Fig. 3g reveals distinct force-response trajectories throughout the contact procedure. Feeding them into a regularized linear discriminant analysis (LDA) model then readily yields a 100% success rate in classification (Fig. 3h; Methods). Such material awareness is a key enabler for autonomous robotic manipulation, guiding adaptive actions from grip-force regulation and slip prevention to the handling of unfamiliar objects[56].

Notably, these demonstrations highlight how the dual functionality of APFE enables flexible sensing strategies to accommodate tasks with different levels of information complexity. For instance, the respiratory and muscular signals can be efficiently retrieved via Fourier-coefficient extraction, whereas cardiac and robotic cases require spectral readout over broader wavelength ranges to resolve subtle wavelength shifts or enable quantitative mapping to physical parameters. The corresponding data-processing procedures are detailed in Supplementary Section 16.

## Optical acoustic sensing

The value of high-throughput spectral acquisition becomes particularly evident when confronting physical signals with intrinsically rapid and high-dimensional features. Optical acoustic sensing represents a natural yet stringent testbed, in which time-varying mechanical vibrations encode dense information at multiple levels of abstraction[57]. We therefore harness APFE to map complex acoustic dynamics into wavelength–time data streams, and deploy tailored AI algorithms to extract hierarchical information, ranging from fundamental kinematic states and waveform characteristics to intricate human speech content (Fig. 4a).

Existing optoacoustic schemes generally either compress the sensor response into one or a few intensity/phase observables, sacrificing the wavelength-resolved information, or retrieve richer spectral details through elaborate wavelength-scanning or multichannel architectures[58]. In contrast, our implementation incorporates simply a compact fiber-optic interferometer with a vibration-responsive membrane (Methods; Supplementary Fig. S13), leveraging APFE’s superior temporal and spectral resolvability to acquire dense data matrices across both dimensions. First, we showcase the system as a high-speed motion monitor by tracking the membrane position based on time-evolving interference spectra. Figure 4b presents the measured motion trajectory, together with the corresponding velocity and acceleration, respectively (Supplementary Section 18). Meanwhile, we examine its frequency-resolving precision in the Fourier domain using a series of single- and dual-frequency acoustic signals. Here, the acoustic features are extracted from the measured wavelength–time matrices through principal component analysis (PCA) and subsequent Fourier transformation (Supplementary Section 19). Figure 4c shows the accurate identification of individual tones across a broad frequency range, from approximately 100 Hz to 5 kHz. Two closely spaced frequency components are also clearly resolved, demonstrating a sub-0.01-Hz frequency resolution.

The evaluation is then extended to complex, real-world applications. As a representative example, impact-acoustic fingerprinting provides a non-destructive approach of characterizing objects through resonance signatures dictated by their material composition and geometry, and is widely used for material identification, structural inspection and defect screening[59]. Here, we interrogate 24 metallic samples spanning different materials and thicknesses by recording their impact-induced vibration responses (Methods). APFE effectively isolates their unique acoustic fingerprints (Fig. 4d; Supplementary Section 20). Paired with a lightweight feature-extraction model, a 100% classification rate is attained (Fig. 4e).

Moreover, we push the analysis towards multifaceted vocal inference using human speech inputs. Our system interrogates the entire AudioMNIST, encompassing 30,000 recordings from 60 diverse speakers, each uttering the digits 0–9 fifty times. Each audio sample yields a two-dimensional matrix containing 4,048 spectra (Methods). For example, Fig. 4f plots the frequency-domain profiles of a complete 0–9 set from one speaker, showing the distinct and highly structured patterns. Accordingly, we develop a multifaceted optoacoustic inference algorithmic framework (MOIAF), harnessing deep representation learning for unified semantic and biometric inference. Figure 4g illustrates its core task-adaptive workflow, which combines hierarchical feature encoding with tailored optimization strategies, such as supervised contrastive learning and consistency regularization (Methods; Supplementary

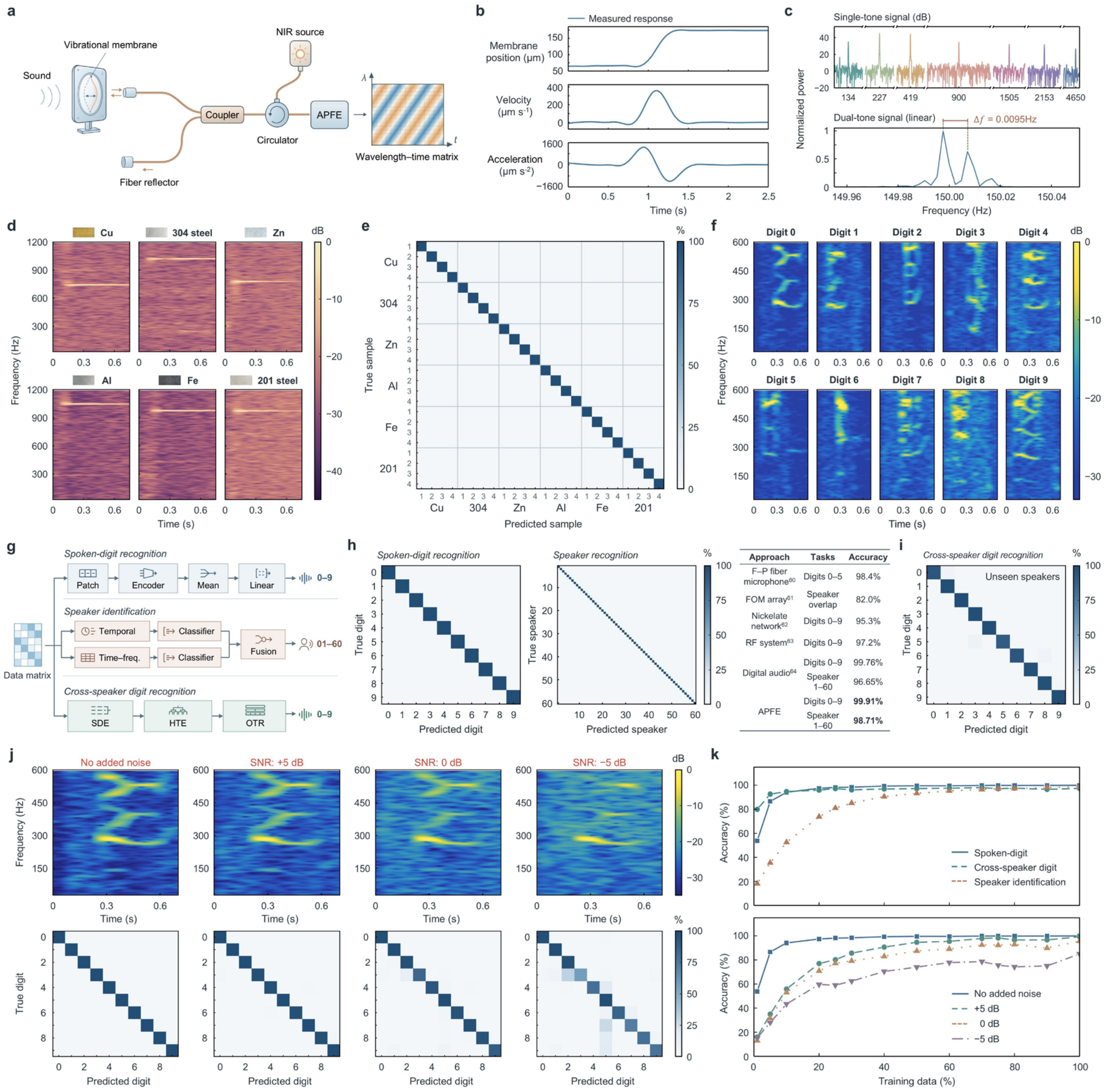

| Approach | Tasks | Accuracy |
| --- | --- | --- |
| F–P fiber microphone[60] | Digits 0–5 | 98.4% |
| FOM array[61] | Speaker overlap | 82.0% |
| Nickelate network[62] | Digits 0–9 | 95.3% |
| RF system[63] | Digits 0–9 | 97.2% |
| Digital audio[64] | Digits 0–9 | 99.76% |
| | Speaker 1–60 | 96.65% |
| APFE | Digits 0–9 | **99.91%** |
| | Speaker 1–60 | **98.71%** |

**Fig. 4 | Optical acoustic sensing for dynamic metrology and intelligent perception.** **a**, Schematic and representative applications of the APFE-based optoacoustic sensor, where acoustic vibrations are transduced into temporal interference spectra through a membrane-coupled fiber interferometer. **b**, High-speed tracking of membrane motion, showing the retrieved displacement trajectory (top), together with the corresponding velocity (middle) and acceleration (bottom). **c**, Frequency-domain characterization of acoustic vibrations, demonstrating precise identification of individual tones across low to high frequencies and discrimination of tone pairs separated by less than 0.01 Hz. **d**, Representative time–frequency signatures of impact-induced vibrations from different metallic materials. **e**, Confusion matrix for acoustic fingerprint-based recognition of 24 metallic samples spanning six materials and four thicknesses per material. **f**, Exemplary time–frequency representations of spoken digits 0–9 from a representative speaker. **g**, Schematic of the MOIAF architecture, illustrating its task-adaptive workflow for three complementary inference tasks: spoken-digit recognition, speaker identity recognition and cross-speaker generalization in digit recognition. **h**, Confusion matrices for spoken-digit and speaker identification, together with a performance comparison against representative acoustic recognition systems. **i**, Confusion matrix for cross-speaker digit recognition, highlighting generalization to previously unseen speakers. **j**, Noise-resilience evaluation under varying levels of additive background noise, with representative time–frequency patterns and their corresponding digit-recognition confusion matrices. **k**, Dataset-ablation analysis illustrating the dependence of digit- and speaker-recognition accuracies on the available training data volume.

Section 21). Following a strictly disjoint train–validation–test split (8:1:1), our model accomplishes 99.91% accuracy for spoken-digit recognition and 98.71% for speaker identification, respectively. This establishes a new record compared to other reported acoustic recognition approaches (Fig. 4h)[60–64]. In addition, our models are specifically engineered for lightweight, edge-compatible deployment. Running on a regular laptop, the entire inference pipeline completes within 1.0 s for both tasks (Supplementary Video 2). This rapid responsiveness highlights APFE’s capabilities as an actionable acoustic interface, allowing practical uses from voiceprint authentication to speech-driven interaction[65].

To further assess the algorithm’s cross-speaker transferability, we conduct a stringent speaker-independent experiment, where a subset of 48 speakers is reserved for training while the remaining 12 speakers are assigned to the validation and test sets (Methods). As a result, the model retains a digit-recognition accuracy of 97.3% for the unseen speakers, demonstrating strong generalization beyond speaker-specific characteristics (Fig. 4i). The noise resilience is also stress-tested by deliberately introducing Gaussian white noise to the audio corpus (Methods; Supplementary Section 22). As shown in Fig. 4j, high accuracies of 99.2% and 95.6% are still maintained when the input SNRs are degraded to +5 dB and 0 dB, respectively. Even under the strongest noise condition tested, i.e., an input SNR of −5 dB—where the played speech has become imperceptible to human ears—the recognition rate remains as high as 85%.

Crucially, we substantiate that underpinning such exceptional precision and robustness is the sheer scale of our experimental dataset. This capacity advantage is systematically examined through a dataset-ablation study, in which the available training data are progressively reduced across all the above tasks (Fig. 4k; Supplementary Section 23). The results reveal a clear and consistent degradation as the data volume shrinks. For instance, reducing the available training data by one order of magnitude lowers the accuracies of spoken-digit recognition, speaker identification and cross-speaker digit recognition to 94.11%, 52.57% and 94.62%, respectively; the digit-recognition accuracies under three different levels of additional noise also decline to 55.8%, 53.0% and 43.4%, respectively. A two-order-of-magnitude reduction in training data further degrades these accuracies to 53.78%, 18.14% and 79.91% without additional noise, and to 16.0%, 13.0% and 15.4% under the respective noise conditions. These findings reveal the pronounced dependence of inference performance on data scale, underscoring the decisive role of APFE’s massive data-acquisition capacity in enabling high-performance downstream modeling.

## Three-dimensional topographic imaging

3D surface profiling is foundational to numerous scientific and manufacturing applications, yet mainstream approaches often demand sophisticated optics and dedicated instrumentation[66]. Reconciling system miniaturization with high measurement precision remains a formidable challenge, with current progress yet to mature beyond the proof-of-concept stage[67]. Here, APFE offers a low-cost chip-scale solution that synergizes metrology-grade imaging, real-time inference, and intelligent automation.

Our implementation is built on a point-scanning interferometric setup with a high-speed translation stage (Fig. 5a; Supplementary Section 24). Local height variations of the target surface are encoded into position-dependent interference spectra through changes in the round-trip optical path, which are rapidly read out by APFE across successive scan positions to generate a quantitative 3D map (Methods; Supplementary Section 25). We first visualize this capability using patterned logo samples (Fig. 5b; Supplementary Fig. S22). The resulting topography exhibits well-resolved height variations from 0 to 200 µm, with representative spectra highlighting the distinct fringe periods associated with different surface elevations (Fig. 5c).

The system’s metrological performance is rigorously validated using references with well-defined geometries (further analysis in Supplementary Section 26). A USAF 1951 resolution target is used to benchmark the lateral resolution. The measured topography clearly distinguishes the fifth element of group 7, which corresponds to a minimum resolvable line width of 2.46 µm (Fig. 5d(i)). Additional imaging of a lithographically patterned array with 8 µm gaps further confirms this micrometer-scale resolution (Fig. 5d(ii)). Meanwhile, axial performance is assessed through repeated height measurements across the plateau of a 220-nm silicon waveguide (Fig. 5e(i)), with statistical analysis

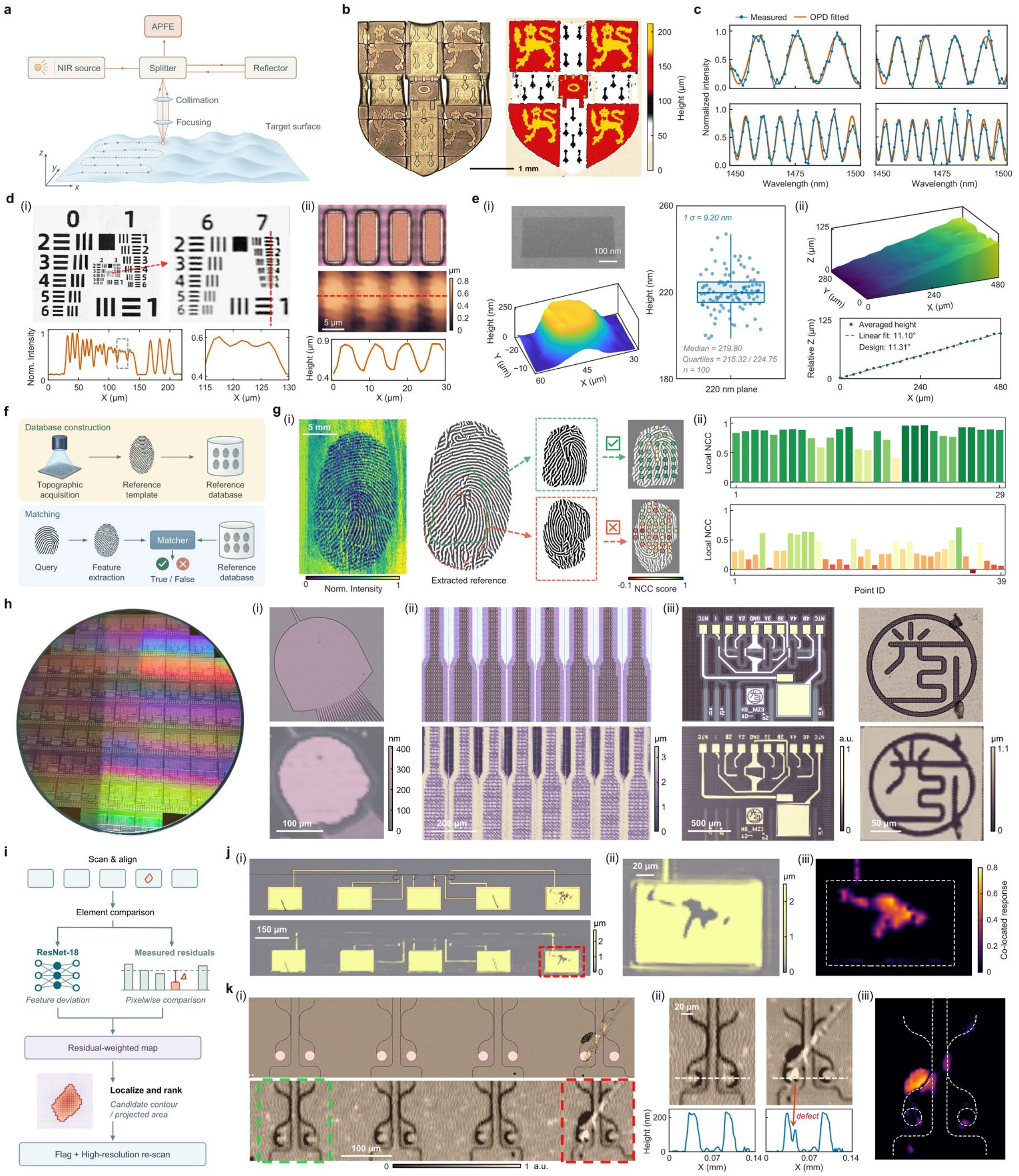

**Fig. 5 | 3D topographic imaging, biometric recognition and automated wafer inspection.** **a**, Schematic of the APFE-based point-scanning imaging system. **b**, Photograph of a patterned logo sample and its measured 3D topography. **c**, Representative interference spectra acquired at different surface heights. **d**, Lateral-resolution characterization: (i) USAF 1951 target with magnified views and corresponding cross-sectional intensity profiles; (ii) lithographically patterned array with its microscope image, measured topography and height profile. **e**, Axial-resolution characterization: (i) SEM image of a 220-nm waveguide, measured topography and statistical analysis; (ii) topography of a 3D-nanoprinted inclined surface and height profile analysis. **f**, Workflow of fingerprint recognition, from database construction to pattern matching. **g**, Fingerprint recognition results: (i) measured topography, extracted reference pattern, matching (green) and non-matching (red) query fragments, with local normalized cross-correlation (NCC) scores; (ii) NCC distributions of two fingerprints. **h**, 3D topographic imaging of a 12-inch SOI wafer, APFE (bottom) versus optical microscopy (top) at three scales: (i) a single component, (ii) a periodic array and (iii) a functional die with a magnified logo detail. **i**, Workflow for automated defect detection in periodic structures. **j**, Inspection of an electrical pad array: (i) microscope image and measured topography; (ii) magnified view of a damaged pad; (iii) algorithm-derived defect localization and severity map. **k**, Inspection of patterned waveguide structures: (i) microscope image and measured topography; (ii) comparison of intact and defective structures with selected height profiles; (iii) algorithm-derived defect localization and severity map.

yielding a $1\sigma$ axial resolution of 9.20 nm (Eq. S49)[68]. We also image a 3D-nanoprinted inclined surface,

accurately resolving its height gradient and inclination angle (11.10° versus the designed 11.31°) while capturing the fine surface irregularities arising from printing imperfections (Fig. 5e(ii)). To the best of our knowledge, this represents the finest axial resolution demonstrated among chip-based profilometry systems (Supplementary Table S7).

We then demonstrate fingerprint imaging and recognition, a classic biometric task that depends on the recovery of fine ridge-valley structures. Figure 5f illustrates the overall workflow, where complete fingerprint topographies are enrolled into a reference database, against which incoming query fragments are structurally matched to produce binary match/no-match decisions (Methods; Supplementary Section 27). Figure 5g(i) exemplifies a measured fingerprint with distinct features, delineating the central core, high-curvature ridge flow and fine minutiae. Unseen fragments, independently collected from either the same finger or different fingers, are then submitted as queries and evaluated through local similarity analysis, yielding correct classification of all tested samples with unambiguous decision confidence (Fig. 5g(ii); Supplementary Section 28).

Lastly, we deploy the system for wafer inspection, addressing a highly sought-after need in the semiconductor industry. Using a full 12-inch SOI wafer as the testing platform, we showcase multiscale topographic imaging across an increasing hierarchy of structural complexity, spanning individual components, micrometer-scale waveguide arrays and millimeter-scale functional dies (Fig. 5h; Supplementary Section 29). APFE accurately resolves their characteristic geometries and three-dimensional surface profiles. Such imaging capability is further elevated into automated inspection by a defect detection algorithmic workflow that combines multiscale ResNet-18 features with measured height residuals[69,70] (Methods; Supplementary Section 30). Anomalies, such as disrupted periodicity and localized surface irregularities, can be effectively identified and trigger follow-up actions, including defect flagging and high-resolution re-scanning (Fig. 5i). We demonstrate this workflow with two representative cases: Figure 5j shows a patterned electrical pad array, with a local breakage readily distinguished by its altered morphology and height distribution. Figure 5k examines an array of patterned waveguide structures, where intact regions retain the expected 220-nm silicon height, while a localized scratch produces a pronounced height depression in the measured height profile and is highlighted in the corresponding defect-response map. Notably, the computational workflow supports real-time inference within the imaging process (Supplementary Video 3), thereby completing an end-to-end loop from sensing to decision-making.

## Discussion and outlook

In this work, we first establish an information-centric theoretical framework that quantifies the information-acquisition capacity of a spectroscopic sensor explicitly from its fundamental physical characteristics (i.e., the spectral-encoding matrix, noise level and spectrum output rate), providing an equitable basis for benchmarking across disparate spectrometer implementations. This framework not only bridges the growing mismatch between conventional static metrics and the actual sensing demands in today’s data-intensive era, but also offers new perspectives on sensor design.

Accordingly, we introduce APFE, which pioneers a distinct pathway for light-to-information conversion through innovations in both operating principles and hardware architecture. By physically implementing programmable Fourier-basis operations, APFE directly extracts the spectral content—either complete spectra or their constituent Fourier coefficients—within the optical domain, without requiring digital reconstruction. Meticulous engineering further endows APFE with exceptional SNR and long-term robustness, allowing the sustained accumulation of massive, learning-scale datasets to fuel increasingly sophisticated spectroscopic models. These breakthroughs shift the operating paradigm of miniaturized spectroscopy from conventional static sampling towards continuous, ultrahigh-throughput spectral streaming. We systematically demonstrate APFE's informational superiority across diverse sensing domains from fiber optics and optoacoustics to 3D profilometry, achieving state-of-the-art performance against competitors.

Looking ahead, we envision spectral informatics evolving towards a deeper fusion of sensor hardware, application domains, and AI algorithms. At the theoretical level, future spectral information analysis should answer not only how much absolute information a sensor can acquire, but also how that information contributes to understanding specific phenomena or accomplishing particular tasks. This progression from task-agnostic assessment to task-aware optimization can guide the design of purpose-built sensing interfaces, balancing hardware overhead against information utility.

Meanwhile, the true potential of AI in spectroscopy lies far beyond recovering spectra from detector signals. By learning from massive, complex and continuously evolving spectral data, AI could uncover underlying physical dynamics, infer hidden states, anticipate emerging events and actively guide subsequent measurements and actions. In addition, should miniaturized sensors become widely embedded in edge devices, such as wearables, robots and industrial systems, their interconnection could create distributed sensing networks with profound scale effects in both spatial and temporal dimensions. Such a data ecosystem opens new opportunities for methodological and functional advances, such as unlabeled self-supervised learning, cross-device knowledge transfer, and individualized adaptive sensing. Ultimately, large-scale data acquisition and algorithmic intelligence will become as important as sensor design itself, elevating spectroscopy from passive observation into an active means of understanding, predicting and interacting with the physical world.

# Methods

## General information-centric model for spectroscopic sensors

### *Spectral encoding and modal decomposition*

Extended Data Fig. 1 provides a schematic overview of the proposed framework. For any spectroscopic sensor, the signal detected in each sampling event is essentially the overlap integral between the input spectrum and the corresponding system spectral response. This process can be expressed in a discretized form as:

$$y = Hs + n \tag{4}$$

where $s \in \mathbb{R}^N$ is the input spectrum, $y \in \mathbb{R}^M$ is the output vector of the detector, $H \in \mathbb{R}^{M \times N}$ is the sensor’s encoding matrix (i.e., transmission matrix), and $n$ is the measurement noise. Varying across device architectures, the $M$ sampling events may correspond to parallel spatial channels, sequential temporal states, or arbitrary combinations thereof, manifesting as different matrices $H$. For example, the $H$ of an ideal dispersive spectrometer is a diagonal square matrix ($M = N$), whereas reconstructive spectrometers typically operate with $M < N$, resulting in an underdetermined system that necessitates compressive algorithms.

Fundamentally, the encoding structure of $H$ defines the mapping between the incident spectrum and the detector responses, which, together with the noise $n$, determines a sensor’s intrinsic capability for capturing spectral information. To quantify this capability, we first express the noise covariance as $R_n = \langle nn^T \rangle$, and perform singular-value decomposition (SVD) on the noise-normalized encoding operator:

$${R_n}^{-1/2} H = U \Gamma V^T \tag{5}$$

where $\Gamma = \text{diag}(\gamma_1, \gamma_2, \ldots, \gamma_r)$ denotes the singular-value matrix, satisfying $\gamma_1 \geq \gamma_2 \geq \cdots \geq \gamma_r \geq 0$ and $r = \text{rank}\left({R_n}^{-1/2} H\right) \leq \min(M, N)$; $U = [u_1, u_2, \ldots, u_r]$ and $V = [v_1, v_2, \ldots, v_r]$ are the matrices of left and right singular vectors, respectively. In particular, each column vector $v_i$ specifies an orthogonal direction in the input spectral space, i.e., a distinct spectral variation pattern whose corresponding detector response is weighted by the singular value $\gamma_i$. We refer to each such direction as a spectral mode. Collectively, these modes span the complete observable spectral subspace available to the sensor, from which independent, non-redundant information can be acquired. Detailed definitions, normalization procedures, and noise modeling are presented in Supplementary Section 1.

Thus, the projection of a given input spectrum onto the *i*th spectral mode is described by:

$$\alpha_i = v_i^T s \tag{6}$$

Expressing the noise-normalized detector output in the basis of the left singular vectors yields:

$$z = U^T {R_n}^{-1/2} y = \Gamma V^T s + \eta \tag{7}$$

where $\eta = U^T {R_n}^{-1/2} n$ denotes the transformed noise vector with unit covariance. Substituting Eq. (7), the response of the *i*th spectral mode is given by:

$$z_i = \gamma_i \alpha_i + \eta_i \tag{8}$$

Consequently, Eq. (8) decomposes the original spectral measurement into a set of orthogonal modal measurements, providing the mathematical foundation for quantifying a sensor’s information content based on the resolvable information carried by each mode.

### *Noise-resolved information depth*

The information depth of each spectral mode is determined by how many distinct levels of spectral variation can be distinguished in the presence of noise. Within the normalized input spectral space, the projection of an input spectrum onto the *i*th mode spans the range:

$$\Delta\alpha_i = \alpha_i^{\text{max}} - \alpha_i^{\text{min}} = \max_j \left(v_{ji}\right) - \min_j (v_{ji}) \tag{9}$$

where $v_{ji}$ is the $j$th spectral component of the $i$th right singular vector. The corresponding modal response range is therefore $\gamma_i \Delta\alpha_i$. We accordingly define the modal resolvability as:

$$\rho_i = \gamma_i \Delta\alpha_i / \kappa \tag{10}$$

where $\kappa$ denotes the minimum distinguishability threshold between two modal response levels on the normalized noise scale (Supplementary Eq. S7). In other words, $\rho_i$ quantifies the number of noise-resolvable intervals accommodated within the accessible response range of the *i*th mode. Thus, the effective mode number entering Eq. (2) is:

$$N_{\text{eff}} = \sum_{i=1}^{r} \mathbb{I}(\rho_i \geq 1) \tag{11}$$

where $\mathbb{I}(\cdot)$ is the indicator function, while the equivalent bit depth of each effective mode can be expressed on a binary scale as:

$$b_{\text{noise},i} = \log_2(1 + \rho_i) \tag{12}$$

Hence, summing the noise-resolved bits over all effective modes yields the spectral-data payload $\mathcal{L}_{\text{spec}}$, as per Eq. (2). Combined with the complete-spectrum output rate $r_{\text{out}}$ (Supplementary Eq. S8), this gives the spectral-data throughput $\Phi$, as defined in Eq. (1).

## All-optical Fourier operation of APFE

### *Fourier-harmonic basis*

For the $n$th unbalanced MZI channel with a power splitting ratio $\rho$, its transmission response is:

$$T_n(\lambda, t) = \rho^2 + (1 - \rho)^2 + 2\rho\,(1 - \rho)\cos(n\vartheta(\lambda) + \phi_n(t)) \tag{13}$$

where $\vartheta(\lambda) = 2\pi n_{eff}(\lambda)\Delta L/\lambda$ is the wavelength-dependent propagation phase associated with the base path-length difference $\Delta L$; and $\phi_n(t)$ is the externally programmed phase shift. The proportional path-length differences $\Delta L_n = n\Delta L$ thereby establish a physical basis of successive Fourier harmonics.

For an input spectrum $s(\lambda)$, evenly distributed among $K$ channels, the output optical power from the $n$th MZI is $P_n(t) = \int \frac{1}{K} s(\lambda) T_n(\lambda, t)\, d\lambda$. The cosine and sine quadratures of the $n$th harmonic are defined as:

$$C_n = \int s(\lambda)\cos(n\vartheta(\lambda))d\lambda, \qquad D_n = \int s(\lambda)\sin(n\vartheta(\lambda))d\lambda \tag{14}$$

The resulting output can then be written as:

$$P_n(t) = bP_0 + a[C_n\cos(\phi_n(t)) - D_n\sin(\phi_n(t))] \tag{15}$$

where $a = 2\rho(1-\rho)/K$ and $b = (\rho^2 + (1-\rho)^2)/K$ denote the modulation amplitude and DC contribution, respectively; and $P_0 = \int s(\lambda)\, d\lambda$ is the total input spectral power. The outputs of all MZI channels are then combined incoherently onto a single photodetector, yielding the general response of APFE, as given in Eq. (3) (where $P_{\mathrm{DC}} = KbP_0$).

### ***Direct spectral readout by harmonic phase programming***

To realize direct spectral readout, the programmable phase shifts are coordinated according to the harmonic order of each MZI. Specifically, introducing a common synthesis coordinate $\psi(t)$, the phase applied to the $n$th harmonic is set as:

$$\phi_n(t) = -n\psi(t). \tag{16}$$

Substitution into Eq. (3) gives:

$$P(t) - P_{\mathrm{DC}} = a\sum_{n=1}^{K}[C_n\cos(n\psi(t)) + D_n\sin(n\psi(t))]. \tag{17}$$

Notably, Eq. (17) constitutes the finite Fourier synthesis of the input spectrum over the available $K$ harmonics. The coordinated phase programming therefore performs this synthesis physically within the photonic circuit, as:

$$P(t) - P_{\mathrm{DC}} \propto \tilde{S}[\psi(t)] \tag{18}$$

where $\tilde{S}$ denotes the spectrum represented by the finite set of Fourier harmonics. The synthesis coordinate $\psi(t)$ can be experimentally calibrated to the wavelength-dependent phase coordinate $\vartheta(\lambda)$, establishing the correspondence:

$$\psi(t) \leftrightarrow \vartheta(\lambda) \tag{19}$$

Consequently, sweeping $\psi(t)$ over time sequentially maps the synthesized spectrum $\tilde{S}$ onto the detector’s time axis.

### ***Quadrature-resolved Fourier-coefficient extraction***

APFE can selectively extract a specific Fourier harmonic by interrogating the corresponding MZI channel under four quadrature phase states:

$$\phi_n = 0,\ \ \pi/2,\ \pi,\ 3\pi/2 \tag{20}$$

According to Eq. (3), these complementary measurements naturally cancel both the common DC contribution and the unchanged contributions from the other channels, giving:

$$C_n = \frac{P(0)-P(\pi)}{2a}, \qquad D_n = \frac{P(3\pi/2)-P(\pi/2)}{2a} \tag{21}$$

The corresponding complex Fourier coefficient is then expressed as:

$$F_n = C_n + iD_n \tag{22}$$

This coefficient-level operation enables the efficient distillation of Fourier-information without necessitating the recovery of the complete spectrum, serving as a native accelerator for analyzing inputs with pronounced periodic features.

## Chip fabrication, packaging and electrical control

The photonic chip is fabricated on a commercial 220 nm SOI platform using standard deep-ultraviolet (DUV) lithography, with a silicon dioxide ($SiO_2$) top cladding. The fabricated chip measures $2.7 \times 4.3$ $mm^2$, and is wire-bonded for electrical fan-out. The optical input is coupled through a polarization-maintaining fiber, while the output is directly coupled to a 300-μm-diameter InGaAs PD (PHOGRAIN XSJ-10-M-300) mounted at the chip edge, allowing the output powers from multiple MZI channels to be incoherently summed on a single detector. The photonic chip, fiber, and PD are all mechanically fixed and secured using adhesive bonding. A thermoelectric cooler (TEC) is mounted beneath the chip and operates together with a custom feedback circuit to maintain a stable device temperature during operation. The auxiliary electronics are built around a microcontroller (MCU), which coordinates the synchronized control and data acquisition of APFE. Multi-channel digital-to-analog converters (DACs), followed by corresponding output amplification, provide 32 independently programmable control signals for the MZI phase shifters. The single-channel PD output is digitized by the integrated high-resolution ADC of the MCU. Implementation details and cost analysis are provided in Supplementary Section 7.

## Wearable biophysical sensing

Wearable biophysical measurements are performed using an elastic strap with embedded FBG sensors (ZX-FBG-2D6H) centered at 1530 nm with a full width at half maximum (FWHM) of around 1 nm. Depending on the sensing task, the strap is tightly wrapped around the chest, upper arm or neck, such that physiological motion induces strain in the FBG and consequently shifts its resonance peak. Accordingly, APFE is operated under either the direct-readout or Fourier-coefficient-extraction scheme, as detailed below. Photographs of the wearable sensor configurations are provided in Supplementary Section 12. All human experiments involve two adult co-authors with informed consent, and are deemed not to require formal ethical review by the Institutional Ethics Committee of Xuzhou Medical University, given their non-invasive nature and absence of medical intervention. No personally identifiable information or sensitive data are collected or disclosed in this study.

For respiratory measurements, a commercial respiratory monitor (Xinyu RESP-P7) is positioned slightly below the FBG strap for reference measurements. Participants remain seated at rest for 30 min before a continuous 20-min recording. During the measurement, two voluntary breath-holding periods of 40–60 s and one session of seated dumbbell curls are introduced. Here, data acquisition is performed through the Fourier-coefficient extraction at four distinct MZI stages, i.e., extracting four independent Fourier coefficients. These coefficients are sequentially acquired throughout the experiment at an effective output rate of 30 Hz, providing sufficient temporal resolution without unnecessary oversampling. Likewise, muscular-motion measurements are also performed through the extraction of four Fourier coefficients at a 30-Hz rate. Participants are instructed to remain seated at rest for 5 min before completing four sets of 15 dumbbell curls using a 3-kg dumbbell (strap wrapped around the biceps brachii). During the final two sets, incomplete curls with progressively reduced motion amplitudes are intentionally introduced to emulate the deterioration in movement quality under muscular fatigue, demonstrating the system’s capability for exercise assessment and corrective guidance.

For cardiac pulse measurements, each participant first remains seated for 30 min to allow the heart rate to stabilize. A 2-min recording is then acquired, after which the participant performs 50 squats to elevate the heart rate above 130 beats $min^{-1}$, followed by a further 10-min seated rest during which the heart rate gradually returns below 90 beats $min^{-1}$. Here, APFE performs direct spectral readout over a 5-nm wavelength window centered around the FBG resonance. The full-spectrum acquisition rate is set at around 244 Hz, sufficient to resolve beat-to-beat cardiac dynamics. A commercial finger-clip heart-rate monitor (LEPU Medical PC-3000) is used as the reference.

## Robotic proprioceptive and tactile sensing

A dexterous robotic hand (Inspire Robots, RH56E2) is instrumented with FBG sensors (ZX-FBG-2D5H; centered at 1550 nm; FWHM, 0.24 nm) for fingertip force sensing, joint-state monitoring and active tactile material recognition. The FBGs are mechanically attached to different locations across the fingers. Here, given the precision requirements of these measurements, APFE consistently employs the direct-readout scheme.

To achieve high-resolution force sensing, an FBG is suspended across a shallow groove at the fingertip, such that normal contact loads induce measurable wavelength shifts. The measured spectral responses are calibrated against the robotic hand’s built-in force sensor under a series of known loads, establishing a calibration curve for force reconstruction. On the other hand, joint-state monitoring is realized using an FBG coupled to an elastic element and housed within a flexible sheath along the dorsal side of the finger. Finger flexion stretches the assembly, converting the geometric deformation into axial strain of the grating and corresponding wavelength shifts. These variations are calibrated simultaneously against the joint states reported by the robotic hand itself to recover the joint angle, with velocity and acceleration subsequently derived from its temporal evolution.

For active tactile material recognition, the FBG is elastically coupled to the fingertip and covered by a compliant silicone layer to enhance frictional interaction with the object surface. Each tactile interrogation follows three sequential stages: normal pressing, tangential sliding and termination of sliding, while maintaining contact. A complete tactile interaction therefore produces a continuous spectral trajectory encompassing contact establishment, frictional modulation and post-sliding recovery. The resulting trajectories are then processed using a feature-based discriminant classification framework, which integrates tactile feature extraction, normal-force correction, and statistical discriminant analysis to enable precise material identification.

## Optical acoustic sensing setup

APFE is configured as an optical acoustic sensor through an interferometric architecture comprising a reference arm and an acoustic sensing arm. Broadband light from a superluminescent diode (SLD) is injected through an optical circulator and divided between the two arms by a 50:50 fiber coupler. The reference arm terminates with a fiber reflector, whereas the sensing arm uses an aluminum–polyethylene composite membrane as the transduction element of an optical microphone, with the compliant polyethylene layer supporting acoustic vibration and the ultrathin aluminum film (1 μm thick) providing the reflective interface for optical readout. To interrogate the membrane motion, light is collimated and expanded before being focused onto the aluminum film by a convex lens; the reflected light is collected along the same optical path and coupled back into the fiber. A tunable delay line adjusts the optical path difference (OPD) between the two arms, allowing the spectral period of the interference fringes to be appropriately configured. Under acoustic excitation, vibration of the aluminum–polyethylene membrane dynamically changes the optical path length of the sensing arm and hence the OPD, producing corresponding shifts in the interference spectrum that are continuously acquired by APFE.

## Acoustic dataset collection and noise-robustness evaluation

Acoustic datasets are constructed by presenting different sound stimuli while continuously acquiring their corresponding spectral responses with APFE. Here, we demonstrate two representative cases: material identification from transient impact-acoustic fingerprints and speech-based content and identity recognition. For the former, 24 metal samples are prepared from six materials—copper, iron, aluminum, zinc, 201 stainless steel and 304 stainless steel—with four thicknesses of 1, 2, 3 and 4 mm for each material. All samples have identical lateral dimensions of 15 cm × 15 cm. Each metal plate is placed on a foam pad and struck at its center using a rubber hammer, with the resulting impact sound recorded using a condenser microphone. The recorded impact sounds are subsequently reproduced through a commercial loudspeaker (JBL PS3500) positioned in front of the sensing membrane. Each recording is replayed three times, during which APFE records the resulting interferometric spectra over 1470–1490 nm at a sampling rate of 50 kHz (corresponding to an output rate of ~2,380 spectra per second). Each acquisition lasts about 2.05 s, yielding 4,880 consecutive spectra that form a dense wavelength–time representation of the acoustic signal. For the latter, we adopt the established AudioMNIST dataset, which includes 30,000 spoken-digit recordings from 60 speakers, with each speaker uttering the digits 0–9 fifty times. These recordings are reproduced through the same loudspeaker (approximately 3.4 s per playback), with APFE operating at a 25 kHz sampling rate over the same spectral range. The resulting spectral matrices each comprise 4,048 consecutive spectra.

Notably, the above measurements are conducted in a conventional laboratory environment without dedicated acoustic isolation, such that the acquired signals naturally contain ambient acoustic disturbances and system noise. To further evaluate the noise robustness of both the sensing hardware and associated recognition algorithms, we digitally introduce Gaussian white noise at prescribed input SNRs into the original audio recordings. We then replay these noisy samples through the same loudspeaker and acquire their spectral matrices under otherwise identical experimental conditions. The acquired data are evaluated using the same trained model across all noise levels, without additional retraining (Supplementary Section 22).

## MOIAF architecture and training

MOIAF comprises three task-specific neural networks for spoken-digit recognition, speaker identification and cross-speaker digit recognition using the spectral matrices acquired by APFE. For the first two tasks, the dataset is partitioned at the original-recording level and stratified by speaker–digit combination, whereas for cross-speaker digit recognition, the partitions are strictly separated by speaker identity. Each task uses 72,000 training, 9,000 validation and 9,000 test samples, with the validation sets used for model selection and the test sets reserved for final evaluation.

Specifically, for spoken-digit recognition, each spectral matrix is first divided along the temporal dimension into overlapping patches, which are then processed by three residual blocks based on a time-series lightweight adaptive network (TSLANet), combining adaptive Fourier-domain filtering with local convolutions. The resulting features are temporally averaged and fed into a ten-class classifier. For speaker identification, a dual-branch architecture is employed to extract complementary temporal and time–frequency features. The temporal branch adopts the same TSLANet-based encoder with independently learned parameters, whereas its time–frequency counterpart applies convolutional operations to normalized log-power spectrograms obtained through short-time Fourier transforms. Both branches extract temporal statistics through mean and standard-deviation pooling, with their classification logits combined through learnable gated fusion. For cross-speaker digit recognition, the measured spectral matrices are enriched with learned instantaneous and short-term dynamic features via spectral dynamic embedding (SDE), followed by hierarchical temporal encoding (HTE) based on a modern temporal convolutional network (ModernTCN). An ordered temporal readout (OTR) module aggregates features over the entire sequence, its halves and quarters, preserving coarse temporal structure for cosine-similarity-based digit classification.

During model training, task-adaptive optimization strategies are employed to accommodate different inference objectives. Spoken-digit recognition is optimized by averaging classification cross-entropy losses over original and augmented inputs. Speaker identification and cross-speaker digit recognition further incorporate supervised contrastive learning, with positive pairs constructed from different digits spoken by the same speaker and the same digit spoken by different speakers, respectively.

The latter additionally employs consistency regularization between predictions for original and augmented inputs. Further details of the network architectures and training strategies are provided in Supplementary Section 21.

## 3D surface profiling and height mapping

To realize 3D surface profiling, APFE is combined with a point-scanning interferometric configuration in which the target surface serves directly as the reflective interface. The target is raster-scanned using a high-speed, high-precision two-dimensional translation stage (Zolix XY5050), which supports sub-micrometer step resolution, translation speeds of up to 10 mm $s^{-1}$, and a $50 \times 50$ $mm^2$ travel range. APFE continuously records the interference spectra over a 50 nm spectral window (1450–1500 nm) across successive lateral positions. At each position, the local optical path difference (OPD) is directly retrieved from the corresponding interferometric readout, which is then converted into a relative surface height according to the round-trip reflection geometry. Assigning these height values to their corresponding scan coordinates yields a quantitative two-dimensional height map and three-dimensional surface topography. Detailed fitting and optimization procedures are provided in Supplementary Section 25.

## Fingerprint extraction and pattern matching

Fingerprint samples are prepared by pressing a fingertip onto a glass slide, depositing natural skin secretions that reproduce the ridge–valley pattern as subtle surface height variations. Fingerprint powder is gently brushed onto the slide, preferentially adhering to the residues and accentuating the ridge structures. The prepared samples are scanned using the imaging system to acquire their three-dimensional surface topographies.

The measured topographies are normalized and converted into ridge-based feature maps. Ridge-period estimation and orientation-guided Gabor filtering are employed to enhance ridge structures, followed by binary ridge extraction and skeletonization. To enable robust identification from partial fingerprints, each query fragment is aligned with the complete reference through complementary feature- and correlation-based matching. The alignment is further refined using enhanced correlation coefficient (ECC)-based affine registration to correct residual shifts and geometric distortions. The final identification result is obtained by jointly evaluating multiple structural cues, including ridge correlation, orientation agreement and skeleton overlap. Ambiguous candidates with insufficient coverage or inadequate separation from competing matches are rejected accordingly.

## Wafer surface inspection

Wafer surface topography is obtained by combining OPD-derived height measurements with reflected intensity information. At each scan position, the height is initially estimated as a weighted mean of all valid OPD-derived heights within the field of view. The initial weights are determined using a Gaussian kernel based on the reflected intensity difference between the target position and each measurement position. Height residuals relative to the current estimate are then calculated, and Huber reweighting is applied to reduce the influence of observations with large residuals. At each iteration, the Gaussian and Huber weights are multiplied and normalized to refine the height estimate. The resulting topography preserves the original scan coordinates, height scale and OPD reference datum. Further details are provided in Supplementary Section 29.

## Defect detection workflow

Defects in wafer arrays are identified by comparing each repeated element with others within the same APFE scan. Multiscale features are extracted from aligned regions of interest using a fine-tuned ResNet-18, and feature deviations are calculated at corresponding positions across the array. These deviations are further weighted by local measurement residuals relative to the median of the reference elements. The eight-connected region with the highest cumulative response is identified as the candidate defect. An anomaly score is then calculated by normalizing its cumulative response by the total number of sampled points within the region of interest, allowing the elements to be ranked according to their anomaly levels. The defect contour and projected area are determined directly from the scan coordinates. Further details are provided in Supplementary Section 30.

## Data availability

All data supporting this study are included within the main text and/or Supplementary Information. Source data are provided with this paper. Additional inquiries regarding the data can be directed to the corresponding author.

## Code availability

The implementations of the various algorithmic models presented in this study, together with the associated experimental datasets, are publicly available through the University of Cambridge Repository at https://doi.org/10.17863/CAM.137977.

## Acknowledgements

This research was mainly supported by GlitterinTech Ltd, but also received support from the UK EPSRC through project QUDOS (EP/T028475/1). The authors thank Kangning Xu, Wanlu Zhang, and Ningning Wang for their assistance with chip design, and Jilin Chen and Yanlong Liang for their experimental assistance. The authors also thank Jinglei Cao for contributions to figure preparation.

## Author contributions

C.Y. proposed and formulated the information-centric framework for spectroscopy, contributed to the hardware design and packaging, planned and assisted with the experiments, and wrote the manuscript. H.D. led the execution of experiments, performed the associated data processing and algorithm development, and contributed to manuscript writing and figure preparation. J.M. conceived the underlying concept and device architecture of APFE, and assisted with device packaging and testing. K.W. developed the MOIAF algorithms for acoustic signal analysis. K.Y. assisted with the mathematical derivations and simulations of the information-centric framework. Y.S., L.L., T.Y., L.M., Y.Y., D.C., I.W., R.P., T.H. and Q.C. provided valuable feedback on the manuscript. The project was supervised by Q.C.

## Competing interests

GlitterinTech Ltd declares a granted patent filed with the China National Intellectual Property Administration (inventors: C.Y. and J.M.; patent number: ZL2024110431483; publication number: CN118896915A), which relates to the sensor architecture described in this manuscript. The authors declare no other competing interests.

# Extended data figures and tables

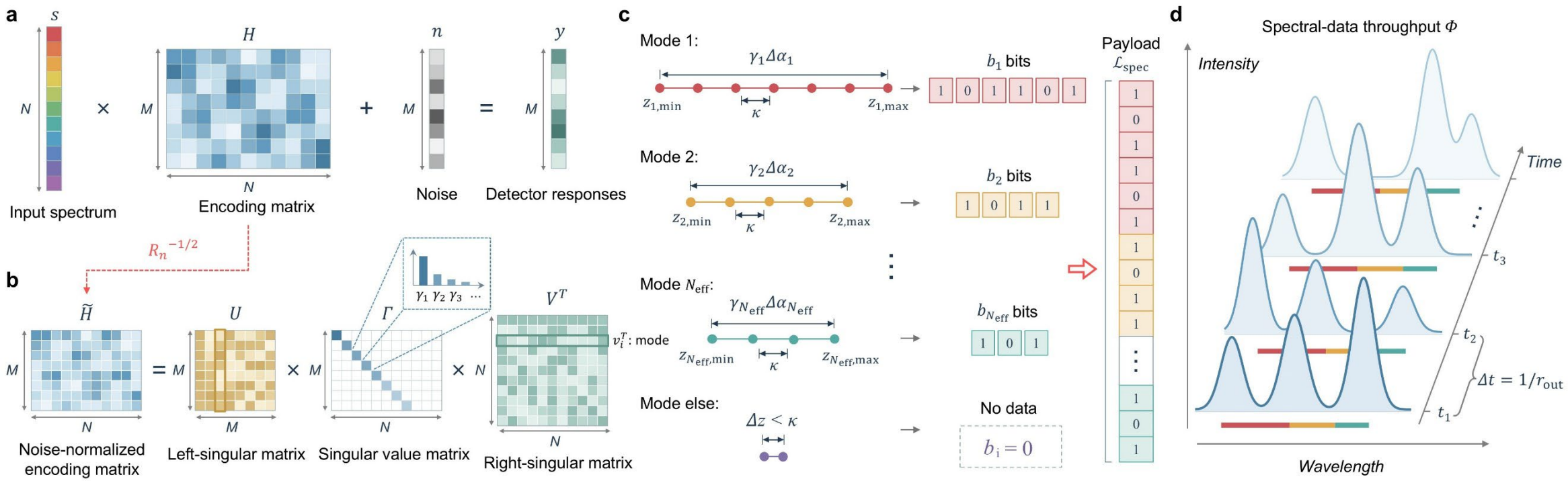

**Extended Data Fig. 1 | Information-centric analytical framework for spectroscopic sensors.** **a**, Generalized measurement model of the sensing process, in which an input spectrum is projected into detector responses through an encoding matrix, along with the measurement noise. **b**, Noise normalization and SVD of the encoding matrix, revealing independent spectral modes and their corresponding singular values. **c**, Quantification of the information depth of each mode based on its accessible dynamic range and noise-resolved distinguishability, which yields the total per-spectrum payload $\mathcal{L}_{\text{spec}}$ in bits. **d**, Sequential spectral measurements at an output rate $r_{\text{out}}$, defining the spectral-data throughput as $\Phi = r_{\text{out}} \mathcal{L}_{\text{spec}}$.

**Extended Data Table 1 | Functional breadth and performance superiority of APFE**

| Domain | Functionality | Key results | Benchmark / Significance |
| --- | --- | --- | --- |
| **General spectroscopy** | Direct spectral readout | 500 nm bandwidth; 1.2–2.5 nm resolution; 14.4 pm peak-position MAE | New bandwidth record for SOI-integrated spectrometers |
| | Fourier-coefficient extraction | Selective, programmable extraction of complex Fourier coefficients | First-of-its-kind functionality |
| **Wearable biophysical sensing** | Respiratory monitoring | Breath-resolved tracking across diverse physiological states | 97.75% rate agreement with commercial reference |
| | Muscular motion | Cycle- and amplitude-resolved muscular monitoring | Intelligent exercise assessment and corrective feedback |
| | Cardiac monitoring | Beat-to-beat pulse waveform acquisition | Continuous, high-fidelity tracking of cardiac dynamics |
| **Robotic perception** | Contact-force sensing | 4.82 mN RMSE | New record† in miniature optical force sensing |
| | Proprioceptive sensing | 0.045 rad / 0.169 rad $s^{-1}$ / 0.524 rad $s^{-2}$ RMSE | Full kinematic tracking of finger motion |
| | Tactile material recognition | 100% success rate | Material perception through active tactile exploration |
| **Optoacoustic sensing** | Frequency discrimination | 0.0095 Hz tone separation; ~100 Hz–5 kHz frequency range | Hyper-resolving optoacoustic metrology |
| | Impact-acoustic recognition | 100% accuracy (24 metal samples) | Joint identification of material composition and thickness |
| | Spoken-digit recognition | 99.91% accuracy | New record† |
| | Speaker identification | 98.71% accuracy (60 speakers) | New record† |
| | Cross-speaker digit recognition | 97.3% accuracy on unseen speakers | First-of-its-kind demonstration |
| | Noise-resilient digit recognition | 99.2% / 95.6% / 85.0% at +5 / 0 / −5 dB SNR | First-of-its-kind demonstration |
| **3D topographic imaging** | Surface profiling | 2.46 µm lateral resolution; 9.20 nm axial ($1\sigma$) resolution | New axial-resolution record† for chip-based profilometry systems |
| | Fingerprint recognition | 100% success rate in fragment matching | Biometric identification from partial 3D topographies |
| | Automated wafer inspection | Multi-scale, high-precision imaging on a 12-inch wafer | Closed-loop defect detection and adaptive feedback |

†Record among the surveyed studies; testing protocols, evaluation metrics and statistical criteria may differ across studies. MAE: mean absolute error. RMSE: root-mean-square error.